\documentclass[aps,pra,twocolumn,superscriptaddress,longbibliography]{revtex4-2}
\usepackage[T1]{fontenc}
\usepackage[utf8]{inputenc}
\usepackage{amsmath,amssymb,bm}
\usepackage{mathtools}
\usepackage{graphicx}
\usepackage{booktabs}
\usepackage{siunitx}
\usepackage{xcolor}
\usepackage{hyperref}
\setcitestyle{numbers,super,sort&compress}
\hypersetup{colorlinks=true,citecolor=blue,linkcolor=blue,urlcolor=blue}

\newcommand{\supercite}[1]{\cite{#1}}
\makeatletter
\renewcommand{\fnum@figure}{Figure~\thefigure}
\makeatother

\begin{document}

\title{Deposition Angle Controlled Growth of All-Silica Columnar Diffraction Gratings}

\author{Lucciano A. Letelier}
\email{lucciano.letelier@ftmc.lt}
\affiliation{Center for Physical Sciences and Technology (FTMC), Savanoriu Ave. 231, LT-02300 Vilnius, Lithuania}

\author{Shih-Hui Gilbert Chang}
\affiliation{Department of Photonics, National Cheng Kung University, Tainan 70101, Taiwan}

\author{Chia-Yuan Chang}
\affiliation{Department of Mechanical Engineering, National Cheng Kung University, Tainan 70101, Taiwan}

\author{Kestutis Staliunas}
\affiliation{ICREA, Passeig Lluis Companys 23, 08010 Barcelona, Spain}
\affiliation{Universitat Politecnica de Catalunya, Departament de Fisica, Rambla Sant Nebridi 22, 08222 Terrassa, Barcelona, Spain}

\author{Lina Grineviciute}
\email{lina.grineviciute@ftmc.lt}
\affiliation{Center for Physical Sciences and Technology (FTMC), Savanoriu Ave. 231, LT-02300 Vilnius, Lithuania}

\begin{abstract}
We demonstrate high-efficiency all-silica diffraction gratings fabricated
by glancing-angle deposition (GLAD) on shallow periodically patterned
fused-silica substrates. During serial bideposition, bidirectional
self-shadowing confines the growth to the template ridges and forms
separated columnar structures. In this way, the final high-aspect-ratio
grating is created during deposition without directly etching the complete
column geometry. A two-dimensional stochastic deposition model was used
to describe the column formation and the influence of the deposition angle
on the resulting morphology. Simulations predict a first-order transmission diffraction efficiency of $99.7\%$ for S-polarized light at the Laue angle, while direct laser measurements at $\lambda = 1030$ nm demonstrate an absolute efficiency of up to $95\%$ at $\theta = 47^\circ$, with a residual zeroth-order transmission of $4.7\%$. These results establish GLAD as a simple and flexible
deposition-based route for fabricating high-efficiency diffraction
gratings.
\end{abstract}

\maketitle
\section{Introduction}

Diffraction gratings are widely used to separate, redirect, and filter
light in spectroscopy, laser systems, optical communications, and
imaging.\supercite{Goodman2005FourierOptics,Hecht2017Optics,
Hutley1982DiffractionGratings}
They are commonly fabricated using
photolithography, electron-beam lithography, and reactive-ion etching.
Although these methods provide high precision, the fabrication of deep
or high-aspect-ratio structures may require several processing steps
and can limit the available materials and geometries.\supercite{Chen2015Nanofabrication,Madou2018FundamentalsMicrofabrication}

Glancing-angle deposition (GLAD) provides an alternative route for
forming columnar nanostructures during thin-film growth. The oblique
vapor flux produces self-shadowing, while the deposition geometry
controls the column width, inclination, porosity, and separation.\supercite{Robbie1997SculpturedThinFilms,
Lakhtakia2005SculpturedThinFilms,
Grineviciute2022OpticalAnisotropy} These properties make GLAD suitable
for producing complex optical structures without directly etching their
complete vertical geometry.
\begin{figure*}[t]
    \centering
    \includegraphics[width=0.85\linewidth]{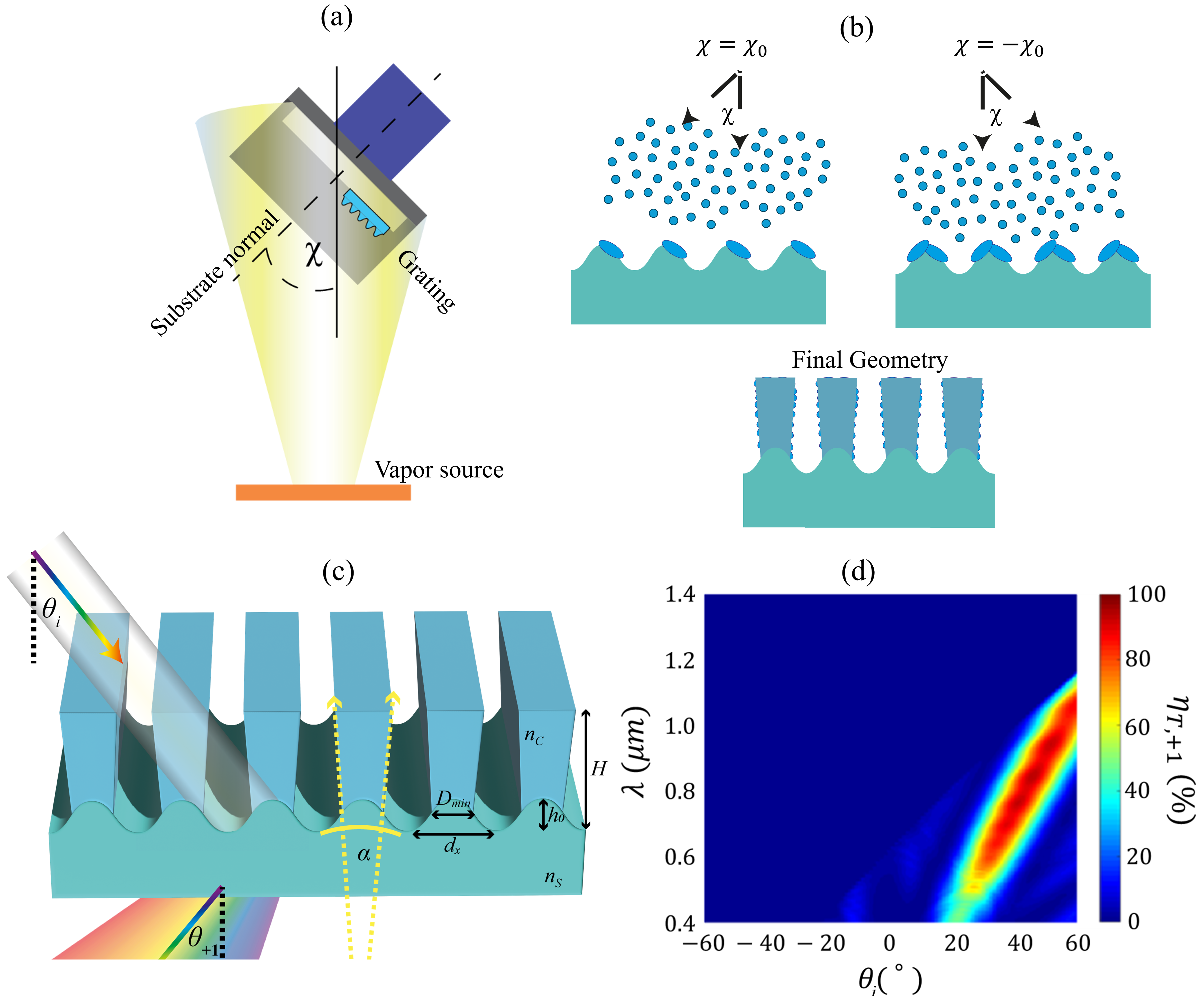}
    \caption{Design and optical response of a GLAD-fabricated columnar diffraction grating. Schematic representation  (a) Deposition geometry. (b) Serial bideposition process and resulting structure, and (c) geometrical schematic of the sculptured grating. (d) FDTD-calculated diffraction efficiency in transmission.}
    \label{fig:GLAD_grating}
\end{figure*}

When GLAD is applied to periodically modulated substrates, the initial
surface profile guides the self-shadowing process and promotes the
formation of periodically arranged columns.\supercite{Jensen2005FunctionalPattern,Dutta2013PeriodicallyPatterned,
Robbie1997SculpturedThinFilms,Grineviciute2022OpticalAnisotropy,
Messier2000OriginEvolution,Hawkeye2007GlancingAngle} In serial
bideposition (SBD), the vapor-flux direction is periodically reversed,
as illustrated in Fig.~\ref{fig:GLAD_grating}(a,b). When the flux is
perpendicular to the grating lines, material accumulates mainly on the
template ridges, while the shadowed regions receive less material.
Larger deposition angles produce wider shadowed regions and narrower
initial columns. In contrast, when the flux is parallel to the grating
lines, the reduced microscale shadowing promotes the formation of a
more continuous film.\supercite{Chen2015Nanofabrication}

Periodically patterned columnar thin films have previously been explored as diffraction gratings, including blazed gratings formed by oblique deposition on patterned substrates,\supercite{Dutta2013PeriodicallyPatterned} and periodic GLAD arrays have been studied mainly from a structural perspective.\supercite{Jensen2005FunctionalPattern,Dick2003ControlledGrowth,Jensen2005PeriodicallyStructured} However, high diffraction efficiency from a deposition-defined grating has not been demonstrated. In particular, it remains unclear how the deposition angle should be chosen to balance column separation against structural stability, and how the resulting column geometry relates to the optimum grating thickness. Here, serial bideposition is used to grow nearly vertical, separated silica columns on a shallow template whose depth is only $h_0 = 200$ nm, roughly $10$ times smaller than the final grating height of $1.82$ $\mu$m. The resulting all-silica grating reaches first-order efficiencies above $90\%$ at $1030$ nm, comparable to etched fused-silica transmission gratings, while the high-aspect-ratio part of the structure is formed during deposition.

The columnar morphology is modeled as divergent structures growing from a periodically modulated substrate.\supercite{Alvarez2011TiO2ThinFilms,Dick2003ControlledGrowth,
Jensen2005PeriodicallyStructured,GonzalezGarcia2011AlignedTiO2} The main geometrical parameters and the calculated first-order transmission response are shown in Fig.~\ref{fig:GLAD_grating}(c,d).
The influence of the deposition angle on the morphology is first studied experimentally and with a stochastic growth model. The grating geometry is then optimized numerically, and the optical response is validated experimentally.

\section{Structural Characterization and Stochastic Growth Modeling}
\label{sec:structural_growth_model}
\subsection{Experimental Structural Characterization}

The columnar morphology was characterized from cross-sectional
scanning electron microscopy (SEM) images. The deposited structure was
approximated as a divergent column growing from the periodically
modulated template.\supercite{Lakhtakia2005SculpturedThinFilms,
Messier2000OriginEvolution} Assuming approximately linear lateral
growth.\supercite{Alvarez2011TiO2ThinFilms,Dick2003ControlledGrowth,
Karabacak2011ThinFilmGrowth} The column width is described by

\begin{equation}
D(H)
=
D_{\min}
+
2H\tan\left(\frac{\alpha}{2}\right),
\qquad D(H)<d_x,
\label{eq:column_width}
\end{equation}

where $D_{\min}$ is the minimum column width, $\alpha$ is the total
divergence angle, $H$ is the height above the template, and $d_x$ is
the grating period.

The experimental values of $D_{\min}$ were obtained from structures
deposited on templates with $d_x=600~\mathrm{nm}$. For the optical
optimization, performed using $d_x=725~\mathrm{nm}$, the minimum width
was proportionally rescaled as

\begin{equation}
D_{\min}(\chi,d_x)
=
\frac{d_x}{600~\mathrm{nm}}
D_{\min}(\chi,600~\mathrm{nm}),
\label{eq:Dmin_rescaling}
\end{equation}

where $\chi$ is measured from the substrate normal. The divergence
angle was assumed to remain approximately unchanged under this
rescaling.

From Eq.~\eqref{eq:column_width}, the divergence angle was determined
from the slope of the measured column-width evolution:

\begin{equation}
\alpha
=
2\arctan\left[
\frac{1}{2}
\frac{\mathrm{d}D}{\mathrm{d}H}
\right].
\label{eq:divergence_angle}
\end{equation}

\begin{figure*}[t!]
    \centering
    \includegraphics[width=0.75\textwidth]{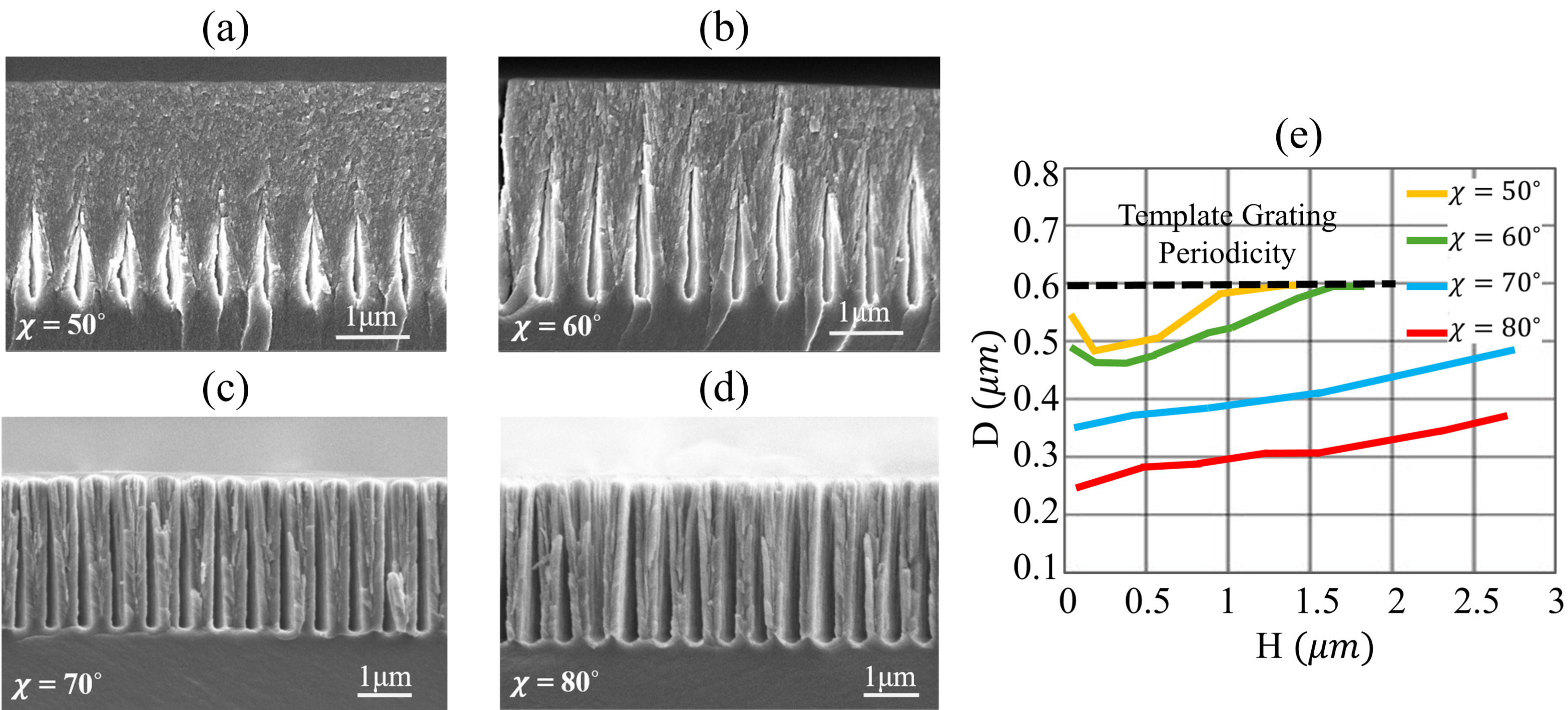}
    \caption{
    Structural characterization of films fabricated by SBD.
    Cross-sectional SEM images of structures deposited at
    $\chi=$ (a) $50^\circ$, (b) $60^\circ$, (c) $70^\circ$, and
    (d) $80^\circ$.
    (e) Mean column width as a function of film thickness for the
    different deposition angles.
    }
    \label{fig:experimental_column_characterization}
\end{figure*}

Figure~\ref{fig:experimental_column_characterization} shows the
cross-sectional SEM images and the measured column-width evolution for
structures deposited at $\chi=50^\circ$, $60^\circ$, $70^\circ$, and
$80^\circ$. The extracted values of $D_{\min}$ and $\alpha$ are listed
in Table~\ref{tab:experimental_geometry}.

\begin{table}[t]
    \centering
    \caption{
    Minimum column width $D_{\min}$ and divergence angle $\alpha$
    extracted from SEM images for different deposition angles $\chi$.
    The template period is $600~\mathrm{nm}$.
    }
    \label{tab:experimental_geometry}
    \begin{tabular}{ccc}
        \hline
        $\chi~({}^{\circ})$ &
        $D_{\min}~(\mathrm{nm})$ &
        $\alpha~({}^{\circ})$ \\
        \hline
        50 & 500 & 5.70 \\
        60 & 450 & 4.00 \\
        70 & 350 & 2.52 \\
        80 & 250 & 2.29 \\
        \hline
    \end{tabular}
\end{table}

Increasing $\chi$ reduces both the initial column width and its lateral
broadening because stronger shadowing limits material deposition
between neighboring ridges. However, angles close to $80^\circ$
produce extended shadowing regions and highly porous structures that
are more sensitive to small variations in the incident flux and may be
mechanically less stable.\supercite{Messier2000OriginEvolution,Hawkeye2007GlancingAngle}
Therefore, $\chi=70^\circ$ was selected as the best balance between
column separation and structural stability for the optical optimization.

\subsection{Stochastic Growth Model}

\begin{figure*}[t!]
    \centering
    \includegraphics[width=0.95\textwidth]{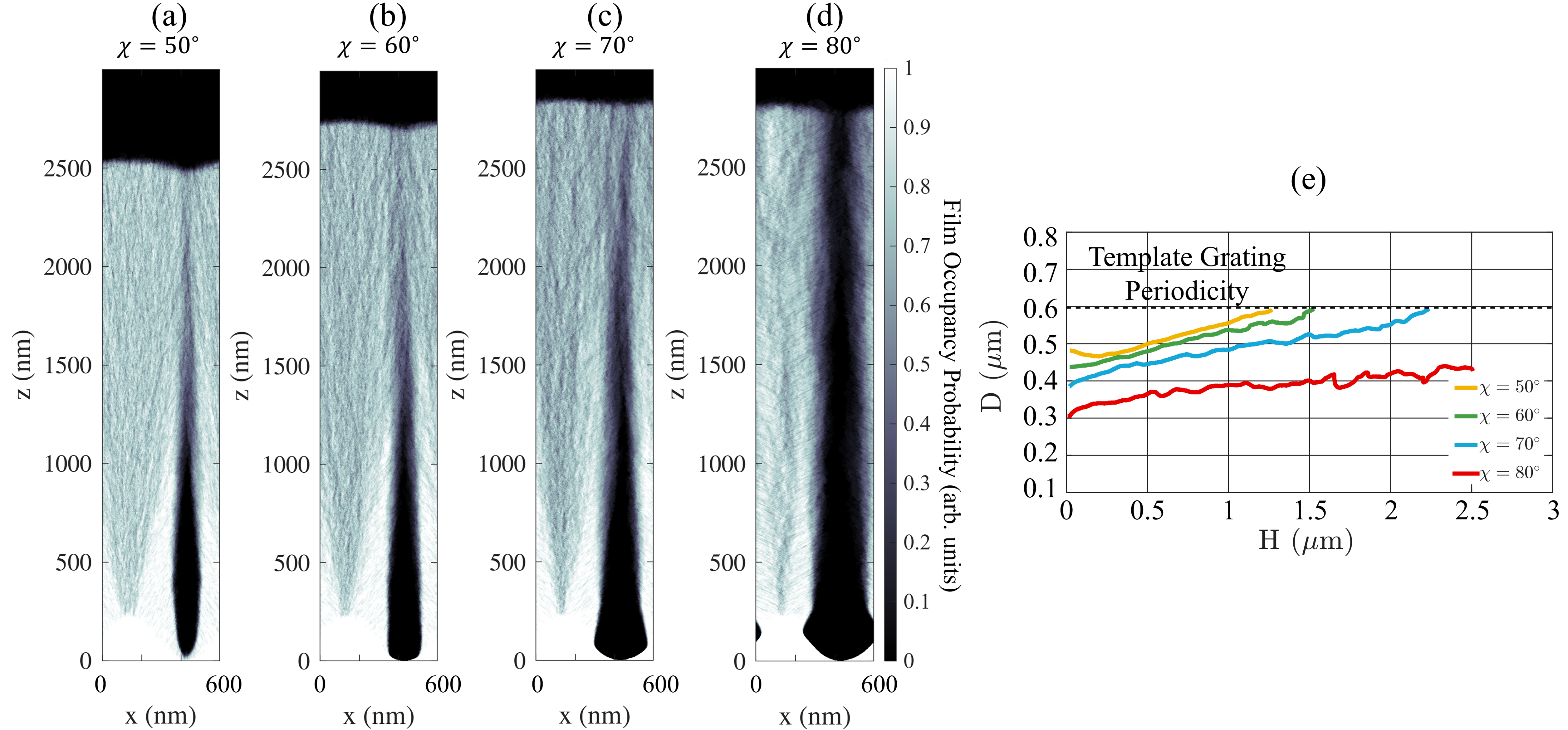}
    \caption{
    Numerical reconstruction and statistical analysis of GLAD
    morphologies on a periodic template.
    (a)--(d) Averaged occupancy probability maps
    $P_{\chi}(x,z)$ obtained from independent stochastic SBD
    simulations for different deposition angles $\chi$.
    (e) Effective column width $D$ as a function of height $H$.
    The dashed horizontal line indicates the template period.
    }
    \label{fig:glad_morphology_statistics}
\end{figure*}

The GLAD growth was simulated using a two-dimensional stochastic model
in the $x$--$z$ plane. The initial substrate profile, $h_0(x)$, was
obtained by aligning and averaging $N_{\mathrm{per}}=19$ experimental
grating periods, as shown in
Fig.~\ref{fig:glad_morphology_statistics}(f). The substrate was defined
by the binary field

\begin{equation}
O(x,z)=
\begin{cases}
1, & z\leq h_0(x),\\
0, & z>h_0(x),
\end{cases}
\label{eq:initial_occupancy}
\end{equation}

where $O=1$ represents solid material and $O=0$ represents empty space.

Deposition was modeled by launching particles at

\begin{equation}
\theta_{\mathrm{ev}}=\chi+\delta\theta,
\qquad
\frac{\Delta x}{\Delta z}
=s(t)\tan\theta_{\mathrm{ev}},
\label{eq:sbd_ray_direction}
\end{equation}

where $\delta\theta$ is the angular spread of the vapor flux and
$s(t)=\pm1$ changes sign every half SBD cycle. The flux therefore
alternates between $+\chi$ and $-\chi$.

Each particle moved until it reached the growing surface or a
neighboring occupied site. Exposed regions received material, while
regions behind the growing structures remained shadowed. This method
reproduces the self-shadowing responsible for column formation in GLAD.\supercite{Tait1992,Smy2000,Hawkeye2007,Bukkuru2020,Thomas2023}

The numerical deposition rate was related to the experimental growth
rate $R$ by

\begin{equation}
F_{\mathrm{geom}}=\frac{R}{\Delta z},
\qquad
\Delta t=\frac{1}{F_{\mathrm{geom}}N_x},
\label{eq:deposition_event_rate}
\end{equation}

where $\Delta z$ is the vertical grid size and $N_x$ is the number of
lateral grid points.

After attachment, particles were allowed to move within a short local
range. The surface diffusion coefficient and diffusion length were
estimated as

\begin{equation}
D_s=
\frac{a^2\nu}{4}
\exp\left(-\frac{E_m}{k_{\mathrm B}T_s}\right),
\qquad
L_d=
\left(\frac{aD_s}{R}\right)^{1/2},
\label{eq:surface_relaxation}
\end{equation}

with $\nu=\nu_0/\sqrt{M_{\mathrm{eff}}}$. The diffusion length controls
only the local particle motion, while the overall column shape is
mainly determined by ballistic deposition and self-shadowing.

The simulations used a growth rate of
$R=0.03~\mathrm{nm\,s^{-1}}$ and a substrate temperature of
$T_s=125^\circ\mathrm{C}$. The remaining parameters were
$a=0.30~\mathrm{nm}$,
$M_{\mathrm{eff}}=60.08~\mathrm{g\,mol^{-1}}$,
$E_m=1.20~\mathrm{eV}$, and
$\nu_0=10^{13}~\mathrm{s^{-1}}$.\supercite{Roder2001,Litton1997,Reuter2019} The angular spread was
$\delta\theta=1^\circ$, and the flux direction was reversed every
$6~\mathrm{s}$, corresponding to an SBD period of
$T_{\mathrm{SBD}}=12~\mathrm{s}$.

For each deposition angle, $N=30$ independent simulations were
performed. Their average occupancy was calculated as

\begin{equation}
P_{\chi}(x,z)
=
\frac{1}{N}
\sum_{i=1}^{N}O_i(x,z).
\label{eq:average_occupancy}
\end{equation}

Regions occupied in all simulations have $P_{\chi}=1$, while lower
values indicate variations in column position and width. The effective
column shape was obtained using a fixed threshold
$P_{\mathrm{th}}=0.3$:

\begin{equation}
M_{\chi}(x,z)=
\begin{cases}
1, & P_{\chi}(x,z)\geq P_{\mathrm{th}},\\
0, & P_{\chi}(x,z)<P_{\mathrm{th}}.
\end{cases}
\label{eq:thresholded_occupancy}
\end{equation}

The effective column width $D(H)$ was measured from the connected
region in $M_{\chi}(x,z)$ at each height, with

\begin{equation}
H=z-z_{\mathrm{ref}},
\label{eq:height_coordinate}
\end{equation}

where $H$ is measured from the template surface. The divergence angle
was obtained from a linear fit using
Eq.~\eqref{eq:divergence_angle}. The resulting values of
$D_{\min}$ and $\alpha$ are shown in
Fig.~\ref{fig:glad_morphology_statistics}(e) and summarized in
Table~\ref{tab:simulated_column_divergence}.

\begin{table}[t]
    \centering
    \caption{
    Simulated minimum column width $D_{\min}$ and divergence angle
    $\alpha$ for different deposition angles $\chi$. The template
    period is $600~\mathrm{nm}$.
    }
    \label{tab:simulated_column_divergence}
    \begin{tabular}{ccc}
        \hline
        $\chi~({}^{\circ})$ &
        $D_{\min}~(\mathrm{nm})$ &
        $\alpha~({}^{\circ})$ \\
        \hline
        50 & 470 & 6.12 \\
        60 & 440 & 5.67 \\
        70 & 390 & 4.29 \\
        80 & 310 & 2.28 \\
        \hline
    \end{tabular}
\end{table}

The model reproduces the experimental decrease in column width and
divergence as the deposition angle increases. At larger angles,
stronger shadowing limits lateral growth. Differences between the
simulation and experiment are expected because the model is
two-dimensional and uses simplified descriptions of the vapor flux and
surface relaxation. Nevertheless, it reproduces the main experimental
trend and confirms that self-shadowing controls the column morphology.

\begin{figure*}[htb!]
    \centering
    \includegraphics[width=0.8\textwidth]{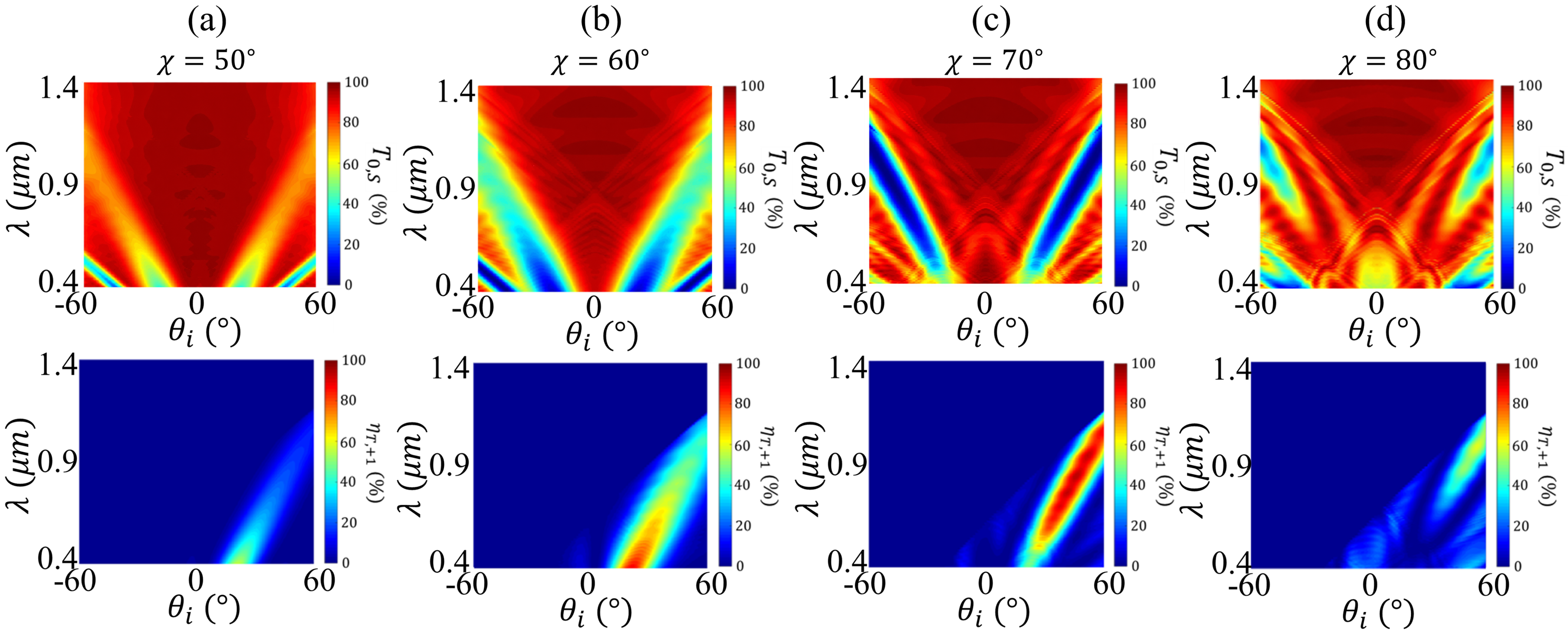}
    \caption{. Numerically calculated transmission response of the experimentally measured GLAD geometries under S-polarized illumination. The columns correspond to deposition angles of $\chi$ = (a) 50$^\circ$, (b) 60$^\circ$, (c) 70$^\circ$, and (d) 80$^\circ$. The top maps shows the zeroth-order transmission $T_{0,S}$, while the bottom row shows the first-order transmission diffraction efficiency $\eta_{T,+1}$ as a function of incidence angle and wavelength.
    }
    \label{fig:sem_geometry_optical_response}
\end{figure*}

\section{Optical Response and Diffraction Efficiency Optimization}

To identify the deposition angle best suited for efficient diffraction, the optical response was first calculated for the geometries extracted from SEM images of the experimental structures. The structures for
$\chi=50^\circ$, $60^\circ$, $70^\circ$, and $80^\circ$ were introduced
directly into the finite-difference
time-domain (FDTD) model. The optical simulations were performed using the finite-difference
time-domain (FDTD) method implemented in Ansys Lumerical.\supercite{Taflove1995,LumericalFDTD}
Bloch boundary conditions were applied along the periodic direction to account for the phase shift between adjacent unit cells under oblique incidence, while perfectly matched layers (PMLs) were used along the propagation direction to absorb outgoing waves and prevent artificial reflections from the simulation boundaries. For each structure, the zeroth-order transmission $T_{0,\mathrm{S}}$ and first-order transmission diffraction efficiency $\eta_{T,+1}$
were calculated for S-polarized light.

Figure~\ref{fig:sem_geometry_optical_response} compares the resulting
angular-spectral maps for a period of $600$ nm. As the columns become more separated, the
transmitted power is progressively transferred from the zeroth order to
the first diffraction order. The structure deposited at
$\chi=70^\circ$ shows the strongest first-order response and the
largest reduction in $T_{0,\mathrm{S}}$. At lower angles, the columns
are more strongly connected, whereas the structure deposited at
$\chi=80^\circ$ shows a weaker diffraction response. These results
support the selection of $\chi=70^\circ$ for the geometrical
optimization.

The divergent column was divided into rectangular layers with a vertical thickness of
$10~\mathrm{nm}$, with the width of each layer determined from Eq.~\eqref{eq:column_width}. The deposition angle was fixed at $\chi=70^\circ$.

The structure was illuminated from air by a broadband planar source. The optimization was performed for S-polarized light at
$\lambda_0=1030~\mathrm{nm}$. For a grating period of
$d_x=725~\mathrm{nm}$, symmetric transmission diffraction occurs when

\begin{equation}
k_{x,\mathrm{out}}=-k_{x,\mathrm{in}}.
\end{equation}

The corresponding external Laue condition is

\begin{equation}
m\lambda=2d_x\sin\theta_{\mathrm L}.
\label{eq:laue_condition}
\end{equation}

For the first diffraction order, $m=1$, at $\lambda=1030~\mathrm{nm}$ the condition for the angle depends on wavelength and grating period.\supercite{Goodman2005FourierOptics,Hutley1982DiffractionGratings}

\begin{equation}
\theta_{\mathrm L}
=
\arcsin\left(\frac{\lambda}{2d_x}\right)
\approx45^\circ
\end{equation}

The simulations were performed for

\begin{equation}
1~\mu\mathrm{m}\leq H\leq3~\mu\mathrm{m},
\qquad
30^\circ\leq\theta_i\leq60^\circ,
\end{equation}

using an angular step of $1^\circ$. Oblique illumination was implemented
using the broadband fixed-angle source technique (BFAST), and the
transmitted field was separated into its diffraction orders. The
refractive indices of the fused-silica substrate and silica columns were
set to $n_{\mathrm S}=n_{\mathrm C}=1.45$ at the target wavelength.\supercite{Tan1998} A nonuniform conformal mesh was
used to resolve the column boundaries.

\begin{figure*}[t!]
    \centering
    \includegraphics[width=0.84\textwidth]{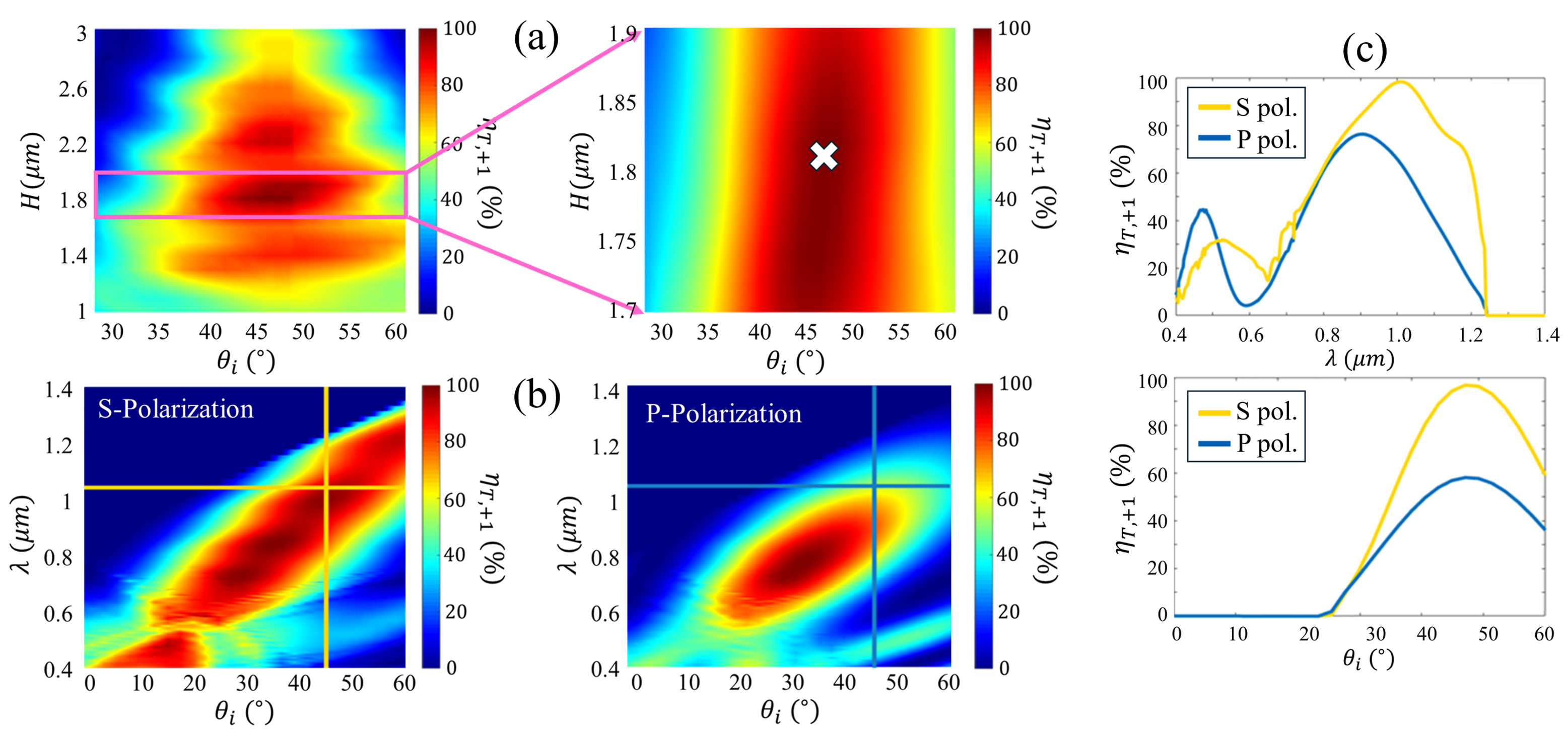}
    \caption{
    Numerical optimization of the GLAD grating at
    $\lambda=1030~\mathrm{nm}$.
    (a) S-polarized first-order transmission diffraction efficiency as
    a function of column height $H$ and incidence angle $\theta_i$.
    The white cross marks the optimum at $H=1.82~\mu\mathrm{m}$.
    (b) Angular--spectral diffraction-efficiency maps for the optimized
    geometry. The guides indicate the target wavelength and Laue angle,
    and the dashed white curve shows the Laue condition.
    (c) Diffraction-efficiency cuts at the Laue angle (top) and at
    $\lambda=1030~\mathrm{nm}$ (bottom).
    }
    \label{fig:optical_optimization}
\end{figure*}

The column height was first scanned with a step of
$0.1~\mu\mathrm{m}$ and then refined using a step of
$0.01~\mu\mathrm{m}$ near the maximum. As shown in
Fig.~\ref{fig:optical_optimization}(a), the optimum height is
$H=1.82~\mu\mathrm{m}$, with the maximum response occurring close to
$\theta_{\mathrm L}\approx45^\circ$.

The optimized geometry was then simulated as a function of wavelength
and incidence angle for both $S$ and $P$ polarizations, as shown in
Fig.~\ref{fig:optical_optimization}(b,c). For S-polarized light, the
first-order transmission diffraction efficiency reaches approximately
$99.7\%$ at $\lambda=1030~\mathrm{nm}$, while the P-polarized efficiency
remains below $50\%$. A simplified coupled-wave model presented in
Supplement~A explains the transfer of power to the first diffraction order
and the existence of an optimum column height.

\section{Experimental Fabrication and Optical Validation}

The optimized gratings were fabricated on periodically modulated
fused-silica substrates by electron-beam evaporation of
$\mathrm{SiO_2}$ using GLAD. The deposition angle was
$\chi=70^\circ$, the growth rate was
$0.03~\mathrm{nm\,s^{-1}}$, and the chamber pressure was approximately
$10^{-5}~\mathrm{mbar}$. The distance between the evaporation source
and the substrate was about $35~\mathrm{cm}$. Deposition continued
until the optimized column height of $H=1.82~\mu\mathrm{m}$ was
reached. During SBD, the vapor-flux direction was reversed every
$6~\mathrm{s}$, as shown in Fig.~\ref{fig:GLAD_grating}(b).

The spectrophotometer is not suitable for direct angular--spectral
measurements of the diffraction efficiency. Therefore, the
zeroth-order transmission, $T_{0,\mathrm{S}}$, was measured instead.
Because the grating is made of a single low-loss dielectric material
with low reflectance, a decrease in $T_{0,\mathrm{S}}$ indicates that
power is transferred to nonzero diffraction orders.

\begin{figure*}[t!]
    \centering
    \includegraphics[width=\textwidth]{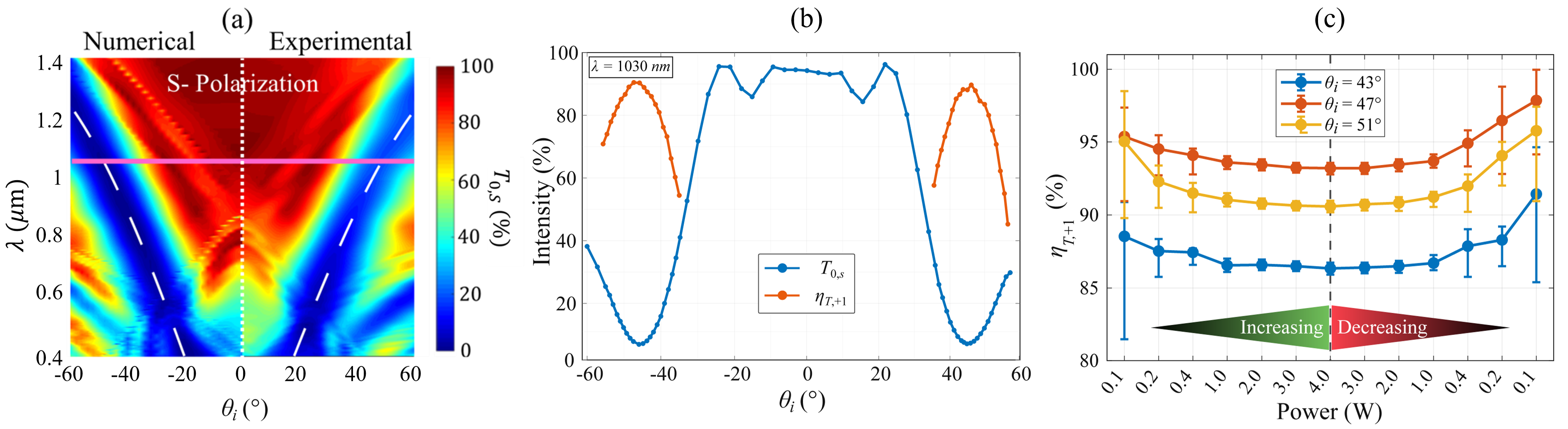}
    \caption{
    Experimental optical validation of the optimized GLAD grating.
    (a) Side-by-side comparison of the numerical and experimental
    zeroth-order transmission maps, $T_{0,\mathrm{S}}$, for
    S-polarized light. The magenta line indicates
    $\lambda=1030~\mathrm{nm}$, and the white dashed curves represent
    the Laue diffraction condition.
    (b) Measured angular dependence of the zeroth-order transmission
    $T_{0,\mathrm{S}}$ and the $+1$ transmission diffraction efficiency
    $\eta_{T,+1}$ at $\lambda=1030~\mathrm{nm}$.
    (c) Measured $\eta_{T,+1}$ during increasing and decreasing
    input-power cycles at $\theta_i=43^\circ$, $47^\circ$, and
    $51^\circ$. The arrows indicate the direction of the power cycle,
    and the error bars represent the measurement uncertainty.
    }
    \label{fig:experimental_validation}
\end{figure*}

The measurements were performed for S-polarized light over incidence
angles from $0^\circ$ to $60^\circ$ and wavelengths from $0.4$ to
$1.4~\mu\mathrm{m}$. Figure~\ref{fig:experimental_validation}(a)
compares the numerical and experimental transmission maps, shown at
negative and positive angles, respectively. Both exhibit a similar
response, with the transmission minimum following the calculated
diffraction region.

The diffraction efficiency was measured directly using a
$\lambda=1030~\mathrm{nm}$ laser. As shown in
Fig.~\ref{fig:experimental_validation}(b), the fabricated grating
reaches a first-order transmission efficiency of approximately $90\%$,
while the minimum zeroth-order transmission is about $4.7\%$.

The measured efficiency is lower than the simulated value of $99.7\%$.
This difference is mainly attributed to variations in column width,
porosity, and effective refractive index introduced during GLAD.\supercite{GonzalezGarcia2012CorrelationLengths,
GonzalezGarcia2010PhotonicCrystals} The effect of refractive-index
variations is discussed further in Supplement~B.

The response was also measured as a function of input power at
$\theta_i=43^\circ$, $47^\circ$, and $51^\circ$. The power was
increased from $0.1$ to $4~\mathrm{W}$ and then reduced to
$0.1~\mathrm{W}$. As shown in
Fig.~\ref{fig:experimental_validation}(c), the diffraction efficiency
changes smoothly and remains above approximately $85\%$ at all three
angles. A moderate decrease is observed during the increasing-power
scan, followed by recovery as the power is reduced. No abrupt loss of
efficiency was observed within the measured power range.

\section{Discussion and Conclusions}

This work shows that glancing-angle deposition can be used to fabricate
high-efficiency diffraction gratings from shallow periodic templates.
During serial bideposition, self-shadowing directs most of the deposited
material toward the template ridges and forms separated silica columns.
As a result, the final grating is built during the
deposition process, without the need to directly etch the complete column structure. This deposition-based fabrication route is the main novelty of the work.

The structural characterization shows that the deposition angle strongly affects the column width, separation, and lateral growth. Larger deposition angles produce stronger shadowing and narrower
columns. Among the tested conditions, $\chi=70^\circ$ provided the best balance between column separation and stable growth. The stochastic model reproduced the main experimental trends and confirmed that
bidirectional self-shadowing is the main mechanism controlling the formation of the columnar grating.

The geometry was optimized for operation at
$\lambda=1030~\mathrm{nm}$. For a column height of
$H=1.82~\mu\mathrm{m}$, the simulations predicted a first-order transmission diffraction efficiency of approximately $99.7\%$ for a refractive index of $n_\text{C}=1.45$. The fabricated grating reached efficiencies above $90\%$, showing that the
GLAD-grown structure can redirect most of the incident light into the first transmitted diffraction order. The efficiency also remained
above approximately $85\%$ during the measured power cycles, with no abrupt loss of performance.

The difference between the simulated and measured efficiencies is mainly attributed to deviations from the ideal geometry, including variations in column width, porosity, effective refractive index, and interface reflections. Despite these differences, the experiment reproduced the main optical behavior predicted by the simulations.

These results demonstrate that GLAD can be used not only to produce porous or anisotropic coatings, but also to fabricate functional all-silica diffraction gratings with high efficiency. The final structure can be controlled through the template geometry, deposition angle, and deposited thickness. This method therefore provides a simple and flexible route for producing efficient gratings for beam redirection and other diffractive optical applications.

\section{Future Perspectives}

The previous sections demonstrated that serial bideposition
(SBD) enables the growth of nearly vertical silica columns
by alternating the deposition direction, compensating
lateral growth and producing highly efficient diffraction
gratings at oblique incidence. However, the same GLAD
process can also be used to produce slanted columns by
maintaining a single deposition direction. In this case,
the asymmetric growth is preserved, breaking the lateral
symmetry of the grating and enabling preferential coupling
into a transmitted diffraction order at normal incidence.

\begin{figure}[htb!]
    \centering
    \includegraphics[width=0.35\textwidth]{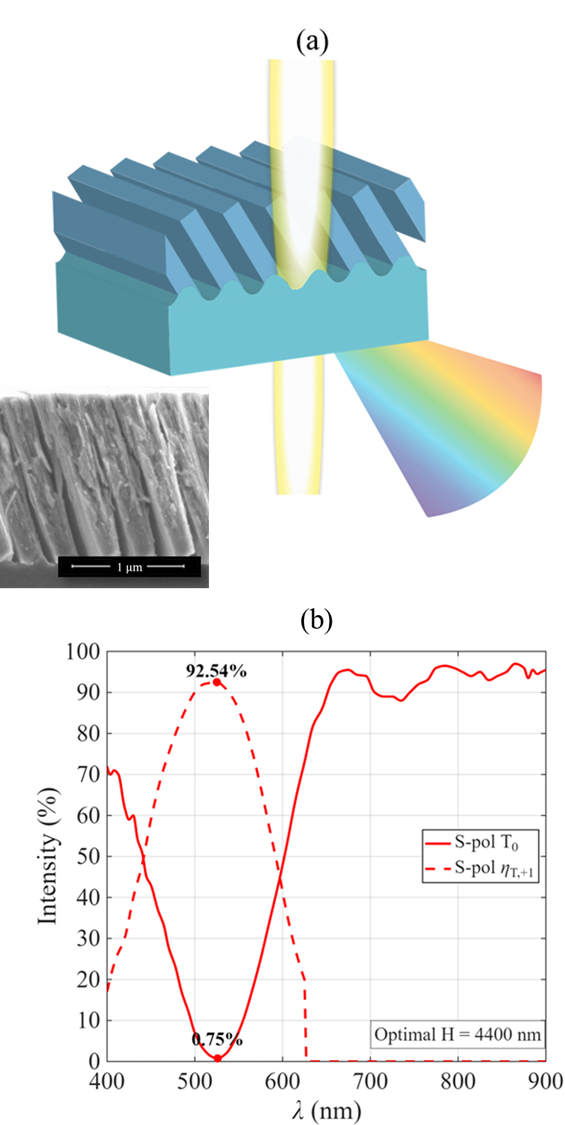}
    \caption{
    Slanted columnar grating. (a) Schematic of first-order diffraction. (b) Cross-sectional SEM image. (c) Simulated S-polarized transmission and diffraction efficiency, reaching 92.54\% at an optimized height of 4.4 $\mu$m.
    }
    \label{fig:slanted_perspective}
\end{figure}

Figure~\ref{fig:slanted_perspective}(a,b) illustrates
the configuration and shows a SEM image
of slanted silica columns deposited at $60^\circ$ from
the substrate normal. To evaluate their optical performance,
the structure was numerically optimized for normal
incidence. For a column height of $H=4.4\,\mu\mathrm{m}$,
simulations predict a maximum first-order transmission
efficiency of $92.54\%$ for S polarization near
$\lambda=525\,\mathrm{nm}$, accompanied by a minimum
zeroth-order transmission of $0.75\%$
(Fig.~\ref{fig:slanted_perspective}(c)).
The first transmitted diffraction order becomes
non-propagating near $625\,\mathrm{nm}$.

These results show that controlling the deposition direction allows GLAD to produce both vertical and slanted gratings for efficient diffraction at different incidence angles.

\begin{acknowledgments}
This work received funding from the Research Council of Lithuania (LMTLT), agreement No. S-LT-TW-24-9. K.S. was supported by the Spanish Ministry of Science, Innovation and Universities (MICINN) under project PID2022-138321NB-C21.
\end{acknowledgments}

\cleardoublepage
\bibliographystyle{apsrev4-2}
\bibliography{references}

\clearpage
\onecolumngrid
\appendix
\renewcommand{\thefigure}{A\arabic{figure}}
\setcounter{figure}{0}
\section{Diffraction Efficiency and Angular Response of Columnar Gratings}
\label{app:angular_response}

We consider a one-dimensional binary columnar grating with period
$d_x$, filling factor $f$, and refractive indices $n_1$ and $n_0$
inside and outside the columns, respectively. The wave propagates
through the grating in Laue geometry, and $\theta$ denotes the internal
propagation angle. A scalar approximation is adopted, retaining only
the incident wave and the first transmitted diffraction order.

The scalar wave equation is

\begin{equation}
\nabla^2 E+k_0^2n^2(x)E=0,
\qquad
k_0=\frac{2\pi}{\lambda}.
\label{eq:scalar_wave_appendix}
\end{equation}

Because the refractive-index distribution is periodic along $x$, it
can be expanded as

\begin{equation}
n^2(x)
=
n_{\mathrm{av}}^2
+
\sum_{m\neq0}C_m e^{iG_mx},
\label{eq:index_fourier_appendix}
\end{equation}

where

\begin{equation}
n_{\mathrm{av}}^2
=
fn_1^2+(1-f)n_0^2,
\qquad
G_m=\frac{2\pi m}{d_x}.
\label{eq:average_index_appendix}
\end{equation}

Only the first spatial harmonic, with $G=2\pi/d_x$, is retained. The
wave number in the average medium is

\begin{equation}
k=k_0n_{\mathrm{av}},
\label{eq:average_wave_number_appendix}
\end{equation}

and the transverse component of the incident wave vector is

\begin{equation}
k_x=k\sin\theta.
\label{eq:kx_appendix}
\end{equation}

For the selected first diffraction order, the transverse component is

\begin{equation}
k_{x,1}=k_x-G.
\label{eq:kx_first_order_appendix}
\end{equation}

The field inside the grating is expressed as a superposition of two
slowly varying waves,

\begin{equation}
\begin{split}
E(x,z)
={}&
A_0(z)e^{i(k_xx+k_zz)}
\\
&+
A_1(z)e^{i[(k_x-G)x+k_{z,1}z]},
\end{split}
\label{eq:field_decomposition_appendix}
\end{equation}

where the longitudinal components satisfy

\begin{equation}
k^2=k_x^2+k_z^2,
\qquad
k^2=(k_x-G)^2+k_{z,1}^2.
\label{eq:dispersion_appendix}
\end{equation}

Close to the Laue condition, the longitudinal wave-vector mismatch is
defined as

\begin{equation}
\Delta k=k_{z,1}-k_z.
\label{eq:detuning_appendix}
\end{equation}

Under the slowly varying envelope approximation, and retaining only
phase-matched terms, the wave equation reduces to

\begin{equation}
\frac{dA_0}{dz}
=
i\kappa A_1e^{-i\Delta k z},
\qquad
\frac{dA_1}{dz}
=
i\kappa^{*}A_0e^{i\Delta k z},
\label{eq:coupled_wave_appendix}
\end{equation}

where the coupling coefficient is approximated by

\begin{equation}
\kappa
=
\frac{k_0^2}{2k_z}C_1.
\label{eq:kappa_appendix}
\end{equation}

The explicit longitudinal phase dependence can be removed by defining

\begin{equation}
B_0=A_0e^{i\Delta k z/2},
\qquad
B_1=A_1e^{-i\Delta k z/2}.
\label{eq:transformed_amplitudes_appendix}
\end{equation}

The coupled equations then become

\begin{equation}
\frac{d}{dz}
\begin{pmatrix}
B_0\\
B_1
\end{pmatrix}
=
i
\begin{pmatrix}
\Delta k/2 & \kappa\\
\kappa^{*} & -\Delta k/2
\end{pmatrix}
\begin{pmatrix}
B_0\\
B_1
\end{pmatrix}.
\label{eq:matrix_coupled_appendix}
\end{equation}

For the boundary conditions

\begin{equation}
A_0(0)=1,
\qquad
A_1(0)=0,
\end{equation}

the generalized coupling frequency is

\begin{equation}
\Omega
=
\sqrt{|\kappa|^2+\frac{\Delta k^2}{4}},
\label{eq:omega_appendix}
\end{equation}

and the field amplitudes are

\begin{equation}
A_0(z)
=
\left[
\cos(\Omega z)
+
i\frac{\Delta k}{2\Omega}\sin(\Omega z)
\right]
e^{-i\Delta k z/2},
\label{eq:A0_solution_appendix}
\end{equation}

\begin{equation}
A_1(z)
=
i\frac{\kappa^{*}}{\Omega}
\sin(\Omega z)e^{i\Delta k z/2}.
\label{eq:A1_solution_appendix}
\end{equation}

The first-order diffraction efficiency is therefore

\begin{equation}
\eta(\theta,z)
=
|A_1|^2
=
\frac{|\kappa|^2}
{|\kappa|^2+\Delta k^2/4}
\sin^2
\left[
z\sqrt{|\kappa|^2+\frac{\Delta k^2}{4}}
\right].
\label{eq:efficiency_appendix}
\end{equation}

At exact Laue resonance, $\Delta k=0$, and the amplitudes reduce to

\begin{equation}
A_0(z)=\cos(|\kappa|z),
\qquad
A_1(z)=i\sin(|\kappa|z).
\label{eq:laue_solution_appendix}
\end{equation}

The optical power consequently oscillates between the incident and
diffracted waves. Complete transfer to the first transmitted order
occurs whenever

\begin{equation}
|\kappa|z
=
\frac{(2p+1)\pi}{2},
\qquad
p=0,1,2,\ldots,
\label{eq:complete_transfer_appendix}
\end{equation}

with the first maximum corresponding to a $\pi/2$ grating.

The Laue resonance condition follows from $k_{z,1}=k_z$, yielding

\begin{equation}
2k\sin\theta_{\mathrm L}=G,
\qquad
\sin\theta_{\mathrm L}
=
\frac{\lambda}{2n_{\mathrm{av}}d_x}.
\label{eq:laue_condition_appendix}
\end{equation}

Here, $\theta_{\mathrm L}$ is the internal Laue angle. The
corresponding external incidence angle is obtained from Snell's law.
For angles close to resonance,

\begin{equation}
\theta=\theta_{\mathrm L}+\delta\theta,
\end{equation}

the longitudinal mismatch can be linearized as

\begin{equation}
\Delta k
\simeq
G(\theta-\theta_{\mathrm L}).
\label{eq:linear_detuning_appendix}
\end{equation}

The sign of this expression depends on the selected diffraction order,
but it does not affect the efficiency because
Eq.~\eqref{eq:efficiency_appendix} depends on $\Delta k^2$.

Introducing the dimensionless detuning and propagation distance,

\begin{equation}
u
=
\frac{\Delta k}{2|\kappa|},
\qquad
\zeta
=
|\kappa|z,
\label{eq:normalized_variables_appendix}
\end{equation}

the diffraction efficiency takes the normalized form

\begin{equation}
\eta(u,\zeta)
=
\frac{1}{1+u^2}
\sin^2
\left(
\zeta\sqrt{1+u^2}
\right).
\label{eq:normalized_efficiency_appendix}
\end{equation}

For a $\pi/2$ grating, $\zeta=\pi/2$, and the exact angular response
becomes

\begin{equation}
\eta_{\pi/2}(u)
=
\frac{1}{1+u^2}
\sin^2
\left[
\frac{\pi}{2}\sqrt{1+u^2}
\right].
\label{eq:pi_half_efficiency_appendix}
\end{equation}

Close to the Laue angle, $|u|\ll1$, this expression can be approximated
by

\begin{equation}
\eta_{\pi/2}(\theta)
\simeq
1-
\left(
\frac{G}{2|\kappa|}
\right)^2
(\theta-\theta_{\mathrm L})^2.
\label{eq:parabolic_efficiency_appendix}
\end{equation}

\begin{figure*}[h!]
    \centering
    \includegraphics[width=\textwidth]{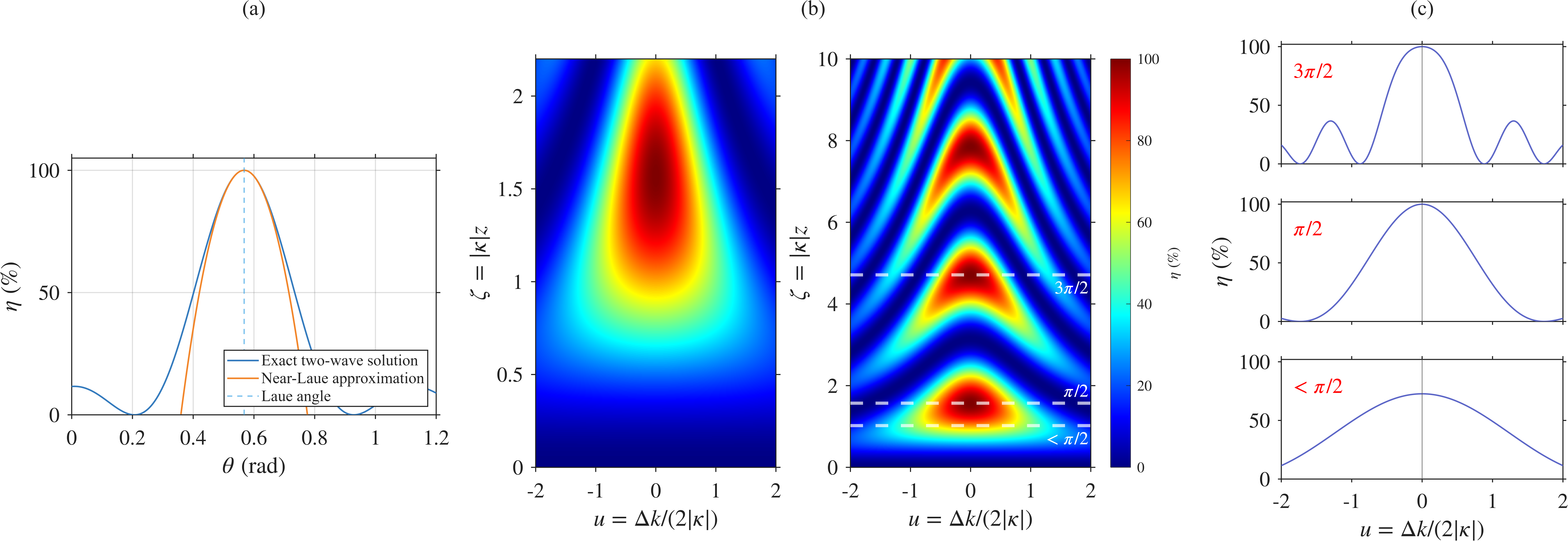}
    \caption{
    Two-wave diffraction response of a columnar grating in Laue
    geometry.
    (a) Angular diffraction efficiency of a $\pi/2$ grating,
    comparing the exact coupled-wave solution with the near-Laue
    parabolic approximation.
    (b) Normalized diffraction-efficiency maps
    $\eta(u,\zeta)$, with
    $u=\Delta k/(2|\kappa|)$ and $\zeta=|\kappa|z$.
    The left map shows the first energy-transfer region,
    $0\leq\zeta\leq2.2$, whereas the right map shows the extended
    evolution over $0\leq\zeta\leq10$. The dashed horizontal lines
    indicate the propagation distances selected for the profiles.
    (c) Diffraction-efficiency profiles as a function of normalized
    detuning for $\zeta<\pi/2$, $\zeta=\pi/2$, and
    $\zeta=3\pi/2$.
    }
    \label{fig:coupled_wave_response}
\end{figure*}

The parabolic approximation describes the central region of the
angular response, whereas the exact coupled-wave solution also
contains weaker side lobes away from resonance, as shown in
Fig.~\ref{fig:coupled_wave_response}(a).

For a binary columnar grating, the first Fourier coefficient is

\begin{equation}
C_1
=
\Delta n^2
\frac{1-e^{-i2\pi f}}{i2\pi},
\qquad
\Delta n^2=n_1^2-n_0^2.
\label{eq:first_fourier_appendix}
\end{equation}

Its magnitude can equivalently be written as

\begin{equation}
|C_1|
=
|\Delta n^2|
\frac{|\sin(\pi f)|}{\pi}.
\label{eq:first_fourier_magnitude_appendix}
\end{equation}

For $f\simeq1$,

\begin{equation}
|C_1|
\simeq
|\Delta n^2|(1-f),
\end{equation}

and the corresponding coupling coefficient becomes
\begin{equation}
|\kappa|
\simeq
\frac{k_0^2}{2k_z}
|\Delta n^2|(1-f).
\label{eq:kappa_high_filling_appendix}
\end{equation}

The angular selectivity is therefore controlled by the refractive-index
contrast, filling factor, and interaction length. For the exact
$\pi/2$ response, the full width at half maximum is approximately

\begin{equation}
\Delta\theta_{\mathrm{FWHM}}
\simeq
3.19\frac{|\kappa|}{G},
\label{eq:angular_fwhm_appendix}
\end{equation}

where the numerical factor follows from the solution of
$\eta_{\pi/2}(u)=1/2$.

Figure~\ref{fig:coupled_wave_response} summarizes the angular and
longitudinal behavior predicted by the two-wave model.
Figure~\ref{fig:coupled_wave_response}(a) compares the exact angular
response of a $\pi/2$ grating with its near-Laue parabolic
approximation. The two maps in
Fig.~\ref{fig:coupled_wave_response}(b) show the evolution of the
diffraction efficiency as a function of normalized detuning and
propagation distance. The left map isolates the first energy-transfer
region, whereas the right map extends the calculation over several
coupling cycles. The dashed horizontal lines identify the propagation
distances used to obtain the profiles in
Fig.~\ref{fig:coupled_wave_response}(c).

For $\zeta<\pi/2$, the interaction length is insufficient to transfer
all the incident power to the diffracted order, and the peak
efficiency remains below unity. At $\zeta=\pi/2$, complete transfer is
obtained at exact resonance and the angular response consists primarily
of a broad central lobe. At $\zeta=3\pi/2$, the on-resonance efficiency
again reaches unity, while additional side lobes appear because
off-resonant components undergo different accumulated coupling phases.
Thus, increasing the interaction length does not continuously increase
the peak efficiency; instead, it produces periodic energy exchange and
a progressively more structured angular response.

\renewcommand{\thefigure}{B\arabic{figure}}
\setcounter{figure}{0}
\section{Effect of the Effective Refractive Index on Diffraction Efficiency}
\label{app:refractive_index}

The numerical optimization presented in the main text assumed a fixed
column refractive index of $n_c=1.45$, corresponding approximately to
bulk $\mathrm{SiO_2}$ at the target wavelength of
$\lambda=1030~\mathrm{nm}$. However, the effective refractive index of
a GLAD-fabricated film can differ from the bulk value because of its
porosity, column separation, and spatial variations in material
density. Its optical response may therefore deviate from that predicted
using a homogeneous bulk index.

\begin{figure*}[h!]
    \centering
    \includegraphics[width=\textwidth]{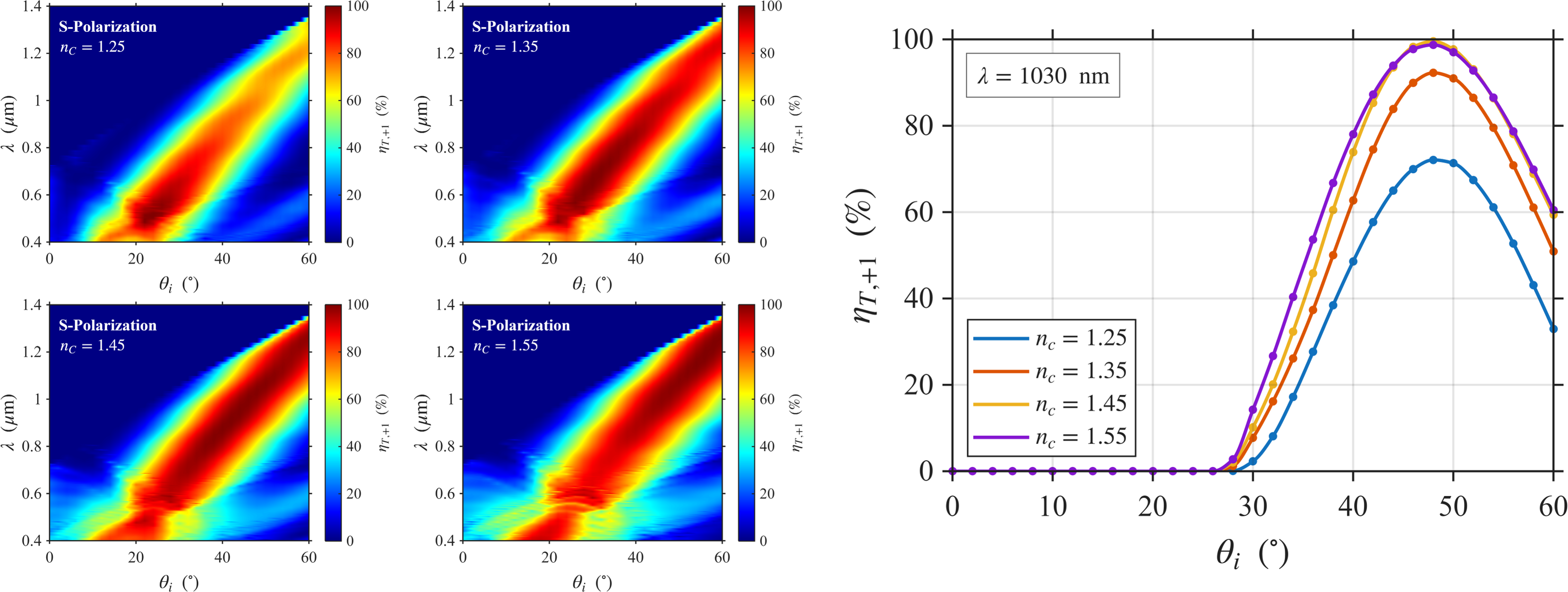}
    \caption{
    Effect of the effective column refractive index $n_c$ on the
    first-order transmission diffraction efficiency.
    Left: wavelength--angle maps of $\eta_{T,+1}$ for
    $n_c=1.25$, $1.35$, $1.45$, and $1.55$, calculated using the
    optimized geometry. Right: angular diffraction efficiency at
    $\lambda=1030~\mathrm{nm}$ for the same refractive indices.
    }
    \label{fig:index_dependence}
\end{figure*}

To evaluate the sensitivity of the optimized structure to this
parameter, the diffraction response was recalculated for
$n_c=1.25$, $1.35$, $1.45$, and $1.55$, while keeping the geometrical
parameters fixed at the values used for the optimized structure in the
main text. The resulting wavelength--angle maps and the corresponding
angular cuts at $\lambda=1030~\mathrm{nm}$ are shown in
Fig.~\ref{fig:index_dependence}.

As shown in Fig.~\ref{fig:index_dependence}, changing $n_c$ produces
only a small variation in the angular position of maximum diffraction,
which remains close to $\theta_i\simeq48^\circ$. This agrees with the
phase-matching analysis presented in Supplement A,
according to which the central diffraction angle is primarily
determined by the grating geometry and the incident wavelength rather
than by moderate variations in the effective column index.

In contrast, the magnitude of the diffraction efficiency is strongly
affected by $n_c$. At $\lambda=1030~\mathrm{nm}$, the maximum efficiency
increases from approximately $72\%$ for $n_c=1.25$ to approximately
$92\%$ for $n_c=1.35$. For $n_c=1.45$ and $1.55$, the peak efficiency
approaches $100\%$, with the nominal value $n_c=1.45$ providing the
largest response. The refractive index therefore affects mainly the
coupling strength and the redistribution of optical power among the
available diffraction orders, rather than the angular phase-matching
condition.

These differences arise from changes in the refractive-index contrast,
modal confinement, and effective coupling coefficient within the
columnar grating. Consequently, uncertainties in the porosity and
effective refractive index of the fabricated film can lead to
substantial differences between the predicted and measured peak
efficiencies, even when the angular position of the diffraction maximum
is reproduced accurately.

\end{document}